\ifdefined\APSLayout
\documentclass[aps,pra,preprint,amsmath,amssymb]{revtex4-2}
\else
\documentclass[11pt,a4paper]{article}
\usepackage[margin=23mm]{geometry}
\fi
\usepackage[T1]{fontenc}
\usepackage{lmodern,amsmath,amssymb,mathtools,bm,booktabs,tabularx,array,graphicx}
\usepackage{microtype,placeins,xcolor}
\usepackage[colorlinks=true,linkcolor=blue!45!black,citecolor=blue!45!black,urlcolor=blue!45!black]{hyperref}
\newcommand{\kb}{k_{\mathrm B}}
\newcommand{\bt}{\beta_{\mathrm T}}
\newcommand{\ep}{\varepsilon}
\newcommand{\dd}{\mathrm d}
\newcommand{\Tr}{\operatorname{Tr}}
\newcommand{\Id}{\mathbb I}
\newcommand{\mean}[1]{\left\langle #1\right\rangle}
\newcommand{\bA}{\bm\alpha}
\newcommand{\bX}{\bm X}
\newcommand{\bJ}{\bm J}

\title{Mesoscopic irreversible thermodynamics: Microscopic foundations, macroscopic correspondence, and tests of coherent dynamics}
\ifdefined\APSLayout
\author{Giorgio Sonnino}
\affiliation{International SOLVAY Institutes for Physics and Chemistry and Universit\'e Libre de Bruxelles (ULB), Brussels, Belgium}
\else
\author{Giorgio Sonnino\\[3pt]\small International SOLVAY Institutes for Physics and Chemistry and\\\small Universit\'e Libre de Bruxelles (ULB), Brussels, Belgium}
\fi
\date{}
\begin{document}
\ifdefined\APSLayout\else\maketitle\fi
\begin{abstract}
Canonical commutation relations and a dimensionless quantization coefficient were introduced as postulates in an earlier formulation of mesoscopic irreversible thermodynamics. We investigate their microscopic foundations, physical interpretation, and experimental consequences. First, calibrated quantum Brownian observables and collective fluctuation limits realize the canonical algebra under stated conditions. A quadratic tracer--reservoir model also recovers classical irreversible transport in a sequential limit. Second, equilibrium current correlations and finite molecular momentum transfers determine the material- and preparation-dependent coefficient $\bt$. In a nonlinear dressed band, collisional and dc-response calibrations give $\bt\simeq3.08\times10^{-4}$ but differ by $0.0218\%$. Third, canonical uncertainties and thermodynamic uncertainty relations constrain different observables. Their coexistence is demonstrated in models with specified hypotheses. Fourth, we identify the coherent entropy-rate operator with calibrated kinetic energy in the Brownian model, establish its relation to the formal time derivative, and distinguish its spectral spacings from measurable reservoir heat exchange. The symmetric and skew parts of the transport tensor have different geometrical and dynamical roles; the microscopic identification of the local skew tensor remains open. Finally, the coherent equation predicts a vanishing fourth finite difference under canonical force translations. A conventional nonlinear band instead gives an ideal interferometric phase of $-1.37$ rad in 10 ms. With independent sector and force calibration, this provides a quantitative test of the proposed closure. The results connect the earlier mesoscopic postulates to microscopic transport and identify conditions under which their physical content can be tested.

\end{abstract}
\ifdefined\APSLayout\maketitle\fi

\section{Introduction}
The description of irreversible processes changes with scale. Macroscopic transport laws relate thermodynamic forces to fluxes, while microscopic quantum mechanics describes the evolution and fluctuations of the underlying degrees of freedom. At mesoscopic scales, neither a description in terms of macroscopic averages alone nor a complete microscopic description is always appropriate. The relevant collective variables, their relaxation times, and the possible persistence of coherence determine which effective laws are useful. Equilibrium transport theory and stochastic thermodynamics provide the established reference frameworks for this problem \cite{Onsager,OnsagerII,DeGroot,Green,Kubo,Callen,Seifert2012,Sekimoto,VdBroeck,JarzynskiReview}. In earlier work, we postulated canonical commutation relations (CCRs) between thermodynamic coordinates and conjugate forces, with a dimensionless coefficient $\bt$ \cite{Sonnino2024E,Sonnino2024Entropy,Sonnino2025}. We later proposed an evolution law for a pure coherent mesoscopic state and a geometry of thermodynamic states based on commutators \cite{SonninoSpinorial2026,SonninoDistance2026}. A heuristic molecular estimate suggested a material-dependent coefficient much smaller than one. Its assumptions limited the accuracy of that estimate. These earlier studies left several fundamental questions unresolved. Which microscopic observables realize the postulated algebra? What determines its coefficient? How is the coherent evolution related to the actual exchange of energy with a reservoir? The present work addresses these issues, rather than introducing a new set of mesoscopic postulates. Our investigation has five objectives, each associated with a specific result.

\begin{enumerate}
\item \textit{Microscopic realization of the mesoscopic algebra.} We identify calibrated force and displacement observables that obey the proposed commutator in Brownian transport. Collective fluctuation limits explain when a central coefficient can survive averaging. A quadratic tracer--reservoir model supplies the classical correspondence, with Onsager and Einstein transport recovered in a controlled sequential limit.

\item \textit{Physical nature and numerical value of the quantization coefficient.} We relate $\bt$ to the decay time of equilibrium current correlations and derive a finite-transfer collision identity beyond linear drag. In a nonlinear band, two distinct microscopic force calibrations agree to within about $0.022\%$ but are not identical. A dilute-gas calculation illustrates a much smaller scale. The coefficient therefore depends on transport, temperature and the calibrated observable; in general it need not reduce to a single scalar.

\item \textit{Relationship to thermodynamic uncertainty relations (TURs).} We distinguish uncertainties of conjugate operators from the entropy-weighted fluctuations of integrated stochastic currents. The comparisons determine why the canonical bound and applicable TURs can coexist without either replacing the other.

\item \textit{Physical meaning and spectrum of the coherent entropy-rate operator.} We establish its microscopic energy correspondence and the factor of two relating it to the formal time-derivative operator on coherent histories. We show why a discrete rate spectrum does not, by itself, imply quantization of physical heat exchange. We also distinguish the roles of the symmetric and skew transport tensors in the geometry and in the coherent flux.

\item \textit{Quantitative experimental tests.} We derive the exact response of the proposed coherent generator to canonical force translations. Its fourth finite difference must vanish. A nonlinear microscopic band supplies a contrasting, nonzero interferometric prediction. The test compares these alternatives in an independently calibrated coherent sector, without fitting the residual phase.
\end{enumerate}

\noindent Quantum fluctuation theory already explains the emergence of canonical algebras for suitable collective observables \cite{Goderis89,GoderisVets,Goderis90,Benatti2017}. The originality here is the physical identification and calibration of the earlier thermodynamic variables, the analysis of their coherent generator and the derivation of an experimental criterion for its applicability. The existence of a canonical algebra alone does not determine the evolution law. Likewise, a local Hermitian transport tensor cannot be inferred merely from the positivity of a microscopic noise spectrum. Our model realizations specify the assumptions needed to make these connections, and the proposed measurements address the remaining constitutive questions.

\noindent The manuscript is organised as follows. In Section~\ref{sec:canonical}, we introduce the canonical thermodynamic variables and clarify their physical meaning. Section~\ref{sec:scale} establishes the microscopic foundations of the thermodynamic quantization coefficient and relates its value to equilibrium current correlations and molecular collision dynamics. In Section~\ref{sec:band}, we illustrate these results through a quantitative investigation of a nonlinear dressed-band model. Section~\ref{sec:coherence} examines the microscopic interpretation and spectral properties of the coherent entropy-rate operator, together with the geometrical structure of mesoscopic thermodynamic states. In Section~\ref{sec:f}, we investigate the microscopic origin and physical significance of the antisymmetric component of the transport tensor. Section~\ref{sec:classical} establishes the correspondence with classical irreversible thermodynamics and clarifies the relationship between canonical uncertainties and thermodynamic uncertainty relations. In Section~\ref{sec:nulltest}, we formulate quantitative experimental tests of the proposed coherent dynamics. Finally, Section~\ref{sec:conclusions} summarises the principal results, discusses their physical implications and identifies the questions that remain open. The mathematical demonstrations, numerical procedures and convergence analyses are presented in Appendices~\ref{app:response}--\ref{app:null}. The numerical examples are model calculations, not experimental observations.

\section{Canonical variables and their physical meaning}
\label{sec:canonical}

Let $\alpha_\mu$ denote a thermodynamic coordinate and $X^\mu$ its conjugate affinity, normalized so that $X^\mu\dd\alpha_\mu$ has units of entropy. In the scalar version of the theory,
\begin{equation}
 [\hat\alpha_\mu,\hat X^\nu]=i\ep\delta_\mu^\nu\Id,
 \qquad \ep=\frac{\bt\kb}{2}
 \label{eq:ccr}
\end{equation}
We use the representation $\hat\alpha_\mu=\alpha_\mu$, $\hat X^\mu=-i\ep\partial_\mu$ on a common smooth core in $L^2(\mathbb R^n)$. This fixes the sign convention throughout. The usual Robertson uncertainty is $\Delta\alpha_\mu\Delta X^\mu\geq\ep/2$ for a fixed channel, with no sum \cite{Robertson}. This is a statement about operator moments. It does not impose a lower bound of $\bt\kb$ on the trajectory entropy of every event. Two fluxes must not be confused. With a coordinate-dependent transport matrix $\tau_{\mu\nu}=g_{\mu\nu}+if_{\mu\nu}$, write
\begin{equation}
 \hat J_\mu=\tau_{\mu\nu}\hat X^\nu,
 \qquad
 \hat{\mathcal J}_\mu=\frac{\dd\widetilde\alpha_\mu}{\dd t}
   =\frac{\hat J_\mu+\hat J_\mu^\dagger}{2}
 \label{eq:fluxdef}
\end{equation}
The formal constitutive relation $\dd\alpha_\mu/\dd t=J_\mu$ uses the former. Physical Heisenberg evolution uses the latter. We take $g$ real symmetric and $f$ real skew-symmetric, with $\tau$ positive Hermitian on the sector studied. Hermiticity is imposed on the constitutive tensor of this model; real classical Hall matrices need not be Hermitian. We reserve three meanings for the rate of entropy. The quadratic operator $\hat\sigma_S=\hat X^\mu\tau_{\mu\nu}\hat X^\nu$ is the coherent rate generator. The formal time derivative $\hat\sigma=+i\ep\partial_t$ satisfies $[\hat\sigma,t]=i\ep\Id$ on smooth histories. Physical entropy exchanged with a reservoir is inferred from its energy-flow or counting observable and temperature, with a specified measurement protocol \cite{LandiPaternostro,Esposito2009,Campisi,Talkner}. These quantities can agree in special classical balances. They are not interchangeable operators.

\section{Determination of the canonical scale}
\label{sec:scale}

\subsection{Response and equilibrium fluctuations}

Consider a Brownian tracer of mass $M$, velocity $p/M$ and momentum relaxation rate $\gamma$. The stationary response to a force $F$ fixes the coefficient $L=T/(M\gamma)$ for the thermodynamic affinity $F/T$. The system momentum supplies a calibrated readout of that affinity, $\hat X=\gamma\hat p/T$. Microscopic translation covariance and the response slope characterize this particular class of estimators, including additive classical measurement noise (Appendix~\ref{app:response}). The argument does not assert that every microscopic apparatus measures the momentum. Using $[q,p]=i\hbar$, one obtains
\begin{equation}
 \bt=\frac{2\hbar\gamma}{\kb T}
 =\frac{2\hbar}{M D_q}
 \label{eq:brownian}
\end{equation}
where $D_q=\kb T/(M\gamma)$ is the classical diffusion constant. The same coefficient follows from the equilibrium canonical current correlation $K(t)$ for a free transport coordinate with finite positive dissipative dc response:
\begin{equation}
 \tau_J=\frac{\int_0^\infty K(t)\dd t}{K(0)},\qquad
 \bt=\frac{2\hbar}{\kb T\tau_J}
 \label{eq:correlation}
\end{equation}
The correlation time need not describe exponential decay. For several independent reciprocal channels, define $A=\int_0^\infty K(t)\dd t$. If the appropriate volume-normalized displacement and current fluctuations have a regular limit and $A, K(0)$ are positive definite, the response identification $\bX=L^{-1}\bJ$, $L=A/\kb$, yields
\begin{equation}
 \mathsf B=\frac{2\hbar}{\kb T}K(0)A^{-1}
 \label{eq:matrix}
\end{equation}
The eigenvalues of $\mathsf B$ are positive under these assumptions. One scalar $\bt$ suffices only when $A$ is proportional to $K(0)$. A change of thermodynamic coordinates cannot remove unequal relaxation scales. The mixed CCR block alone does not determine the rest of the fluctuation algebra. Appendix~\ref{app:response} states the sum rule and the assumptions needed for it. In particular, a bulk polarization is not automatically a local fluctuation observable.
\begin{figure}[htbp]
\centering
\includegraphics[width=.73\linewidth]{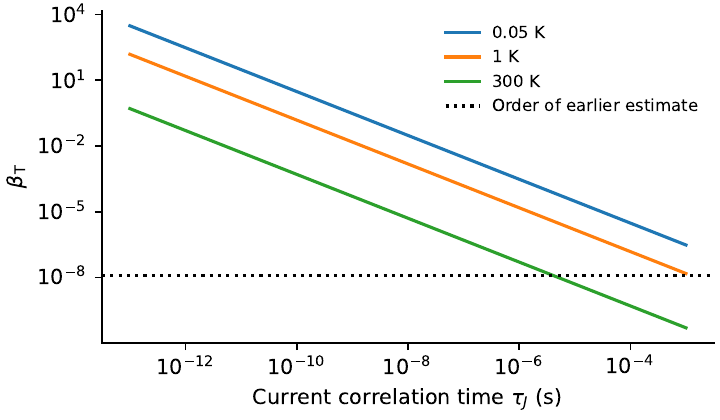}
\caption{Response-calibrated scale from Eq.~(\ref{eq:correlation}) at three temperatures. The horizontal line indicates the order of magnitude of the earlier estimate. These curves are model relations, not observed values. A finite dissipative correlation time and the force calibration are required.}
\label{fig:scale}
\end{figure}
A slow relaxation can give $\bt\ll1$; a short relaxation at low temperature can give much larger values. Figure~\ref{fig:scale} illustrates the range without assuming a universal bound of one. At 300 K, relaxation times of 0.1, 1 and 10 ps give 0.509, 0.0509 and 0.00509, respectively. A scale of $1.2\times10^{-8}$ at the same temperature corresponds to about $4.24\,\mu$s. This comparison supports the material dependence of the heuristic estimate, but does not validate its original numerical assumptions. Electrical conduction, thermal conduction and multicomponent diffusion can all use Eq.~(\ref{eq:matrix}) when the stated Green--Kubo and canonical hypotheses hold. Thermal affinities and heat-current projections require particular care \cite{Luttinger,Chester,Li2014,Marcolongo2016,Ercole2016}. We do not infer a commutator from a measured conductivity alone.

\subsection{Finite molecular momentum transfers}

Collisions provide a more direct physical route. For a tracer, let $W(\bm p,\bm Q)$ be the transition rate density for $\bm p\mapsto\bm p+\bm Q$. Define the drag $A_j(\bm p)=\int Q_j W\dd\bm Q$ and collision second moment $B_{ij}(\bm p)=\int Q_iQ_j W\dd\bm Q$. The second moment measures the strength of the discrete collision fluctuations. Detailed balance with a Gibbs momentum distribution $\pi(\bm p)$ gives the exact identity
\begin{equation}
 \mean{p_i(-A_j)}_\pi=\frac12\mean{B_{ij}}_\pi
 \label{eq:collisionfluct}
\end{equation}
No small-recoil expansion enters this equation. It links drag and fluctuations through the same microscopic transitions. For the operational collisional affinity $\hat X_j^{\rm coll}=-A_j(\hat{\bm p})/T$, the single-particle commutator is generally not central. For the stated Gibbs momentum marginal, and assuming regular canonical displacement observables in an independent-copy or clustering fluctuation limit, the central mixed-block coefficient is
\begin{equation}
 \mathsf B_{ij}^{\rm coll}
  =\frac{\hbar}{(\kb T)^2}
  \int \dd\bm p\,\dd\bm Q\,\pi(\bm p)W(\bm p,\bm Q)\,Q_j\times[v_i(\bm p+\bm Q)-v_i(\bm p)]
\label{eq:collbeta}
\end{equation}
Here $v_i=\partial E/\partial p_i$ is the velocity of the actual band. Appendix~\ref{app:collision} proves this expression by a detailed-balance Dirichlet identity. The trace is positive for a strictly convex dispersion and nonzero momentum transfers. Isotropy makes the matrix a positive scalar multiple of the identity. General nonspherical systems need separate matrix tests. In a quadratic band $E=p^2/(2M)$, Eq.~(\ref{eq:collbeta}) reduces to $\hbar\mean{B_{ij}}/(M(\kb T)^2)$. In the linear-drag Brownian limit $\mean B_{ij}=2M\gamma\kb T\delta_{ij}$ and Eq.~(\ref{eq:brownian}) follows. In dilute gases a quantum differential scattering cross section determines the collision moments \cite{Hornberger,Vacchini,Taylor}. A heavy tracer with hard-sphere scattering gives $\bt\simeq1.2\times10^{-8}$ at 300 K for a density near $1.6\times10^{22}\,\mathrm{m}^{-3}$ in the illustrative model in the appendix. The numerical agreement is an order-of-magnitude check, not a measurement (Fig.~\ref{fig:gas}). When collisions disappear, the drag-defined coefficient tends to zero. A freely moving particle still obeys microscopic CCRs. Its dissipative relaxation time diverges, and its normal dc mobility ceases to be finite. This explains why the mesoscopic transport scale need not track the bare quantum constant.

\section{A nonlinear transport example}
\label{sec:band}

To retain the finite-recoil terms, we use two internal sectors of opposite chirality coupled to the same planar motion. Set
\begin{equation}
 h(\bm p)=v p_x\sigma_x+v p_y\sigma_y+\Delta\sigma_z
\end{equation}
and choose the four-component Hamiltonian symbol
\begin{equation}
 H=\frac{p^2}{2M}\Id_4+h\otimes\Id_2+
       \lambda(x)\Id_2\otimes h^*+
       \frac{\zeta(x)}{\Delta}h\otimes h^*
 \label{eq:fourH}
\end{equation}
We use Weyl ordering and
$\lambda=1+0.9\sin(x/\ell)$, $\zeta=-0.5+0.45\sin(x/\ell)$.
The lowest-band dispersion, at fixed $x$, is
\begin{equation}
 E_-=\frac{p^2}{2M}-(1+\lambda)\sqrt{\Delta^2+v^2p^2}
       +\frac{\zeta}{\Delta}(\Delta^2+v^2p^2)
 \label{eq:disp}
\end{equation}
Its zero-momentum curvature corresponds to
$M_{\rm eff}^{-1}=M^{-1}-3v^2/\Delta$
The dispersion is nonlinear away from the band minimum. We do not replace it by its quadratic expansion in the collision calculation. Use $M=6\,\mathrm u$, $v=5$ mm/s, $\Delta/h=5$ kHz and $\ell=10\,\mu$m. The modeled reservoir is a dilute two-dimensional Maxwell gas of mass $7\,\mathrm u$, temperature 50 nK and density $10^{10}\,\mathrm{m}^{-2}$. A weak contact interaction in the Born approximation produces a transition kernel with the lower-band spinor overlap retained. All parameters specify an illustrative model, not an actual cold-atom sample. Appendix~\ref{app:band} gives the kernel and quadrature. The collision coefficient in Eq.~(\ref{eq:collbeta}) can be compared with the response-calibrated coefficient. For the latter, let $\mathcal C$ be the reversible momentum collision generator. For a single Cartesian component,
\begin{equation}
 g=\frac{\mean{v_i,(-\mathcal C)^{-1}v_i}_\pi}{\kb},
 \qquad
 \bt^{\rm resp}=\frac{2\hbar}{\kb g}\mean{\partial_{p_i}v_i}_\pi
 \label{eq:respband}
\end{equation}
The notation $\mean{a,b}_\pi$ denotes the classical weighted inner product. The inverse acts on centered functions. Table~\ref{tab:coll} shows the results without fitting an energy or phase.
\begin{table}[htbp]
\centering
\caption{Finite-transfer calibration in three frozen spatial patches. Numerical values from the finest quadrature of the initial spatial scan (150 radial and 1024 angular nodes). The refined center calculation is given below. $g$ has units K s/kg.}
\label{tab:coll}
\begin{tabular}{rrrr}
\toprule
$\sin(x/\ell)$ & $g/10^{18}$ & $10^4\bt^{\rm coll}$ & $10^4\bt^{\rm resp}$\\
\midrule
$-1$ & 3.8748 & 3.07732 & 3.07669\\
0    & 3.8864 & 3.07799 & 3.07732\\
1    & 3.8980 & 3.07863 & 3.07792\\
\bottomrule
\end{tabular}
\end{table}
\begin{figure}[htbp]
\centering
\includegraphics[width=\linewidth]{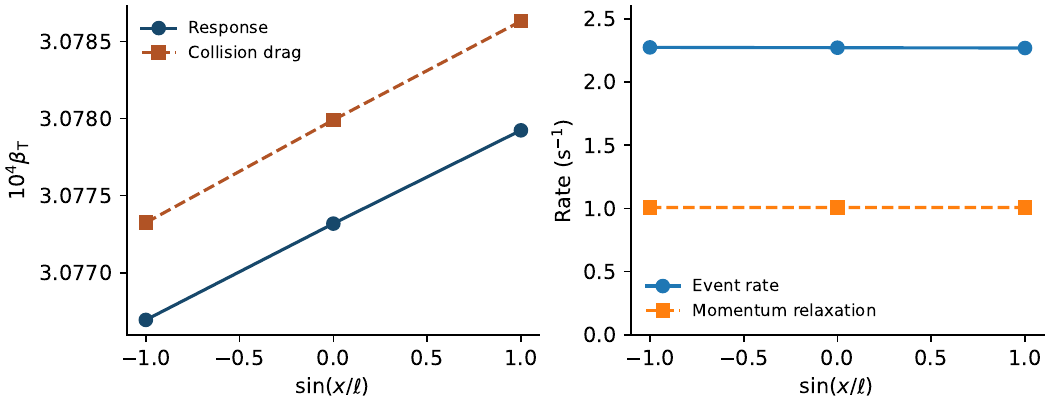}
\caption{Finite-transfer calibration of the two force definitions (left). The mean collision-event rate and momentum relaxation rate are distinct (right). The event-rate curve is from the initial spatial scan and is not converged; the independently refined center-patch value is given in Appendix~\ref{app:band}.}
\label{fig:coll}
\end{figure}
The refined center-patch coefficients are $\bt^{\rm coll}=3.0779831\times10^{-4}$ and $\bt^{\rm resp}\simeq3.077312\times10^{-4}$. Their relative difference is $0.02182\%$. This exceeds the empirical quadrature error indicators discussed in Appendix~\ref{app:band}, although those indicators are not rigorous error bounds. Beyond linear drag, a drag-defined force and a velocity-defined force need not have identical commutators. Nor does an equilibrium central average justify imposing an exact one-particle canonical algebra for arbitrary momenta. For a fixed Gibbs preparation and collision kernel the collisional value is determined. It is not a preparation-independent constant of the material in every state. We use $\bt\simeq3.08\times10^{-4}$ only as a nearly constant local estimate; the difference is a test of the calibration, not evidence for two fundamental quantization constants. The refined mean collision rate at the center is $2.1921\,\mathrm{s}^{-1}$, whereas the momentum relaxation scale in the initial scan is about $1.008\,\mathrm{s}^{-1}$. These are different quantities. If collisions are monitored, the no-event branch remains pure for an initially pure state, but its normalized evolution need not be unitary because the total event rate can depend on momentum. Quantum-trajectory theory supplies this distinction \cite{Molmer1993,Gardiner,Breuer}. An estimate $e^{-2.1921t}$ (with $t$ in seconds) for the probability of no event is useful for planning but does not replace a calculation of the full conditional propagator.

\section{Pure coherent dynamics and its geometry}
\label{sec:coherence}

The previously proposed pure coherent law is
\begin{equation}
 i\bt\kb\partial_t\phi=\hat\sigma_S\phi,
 \qquad
 \hat\sigma_S=\hat X^\mu\tau_{\mu\nu}\hat X^\nu
 \label{eq:pure}
\end{equation}
It is not a master equation for a mixed state. A uniformly positive bounded Hermitian $\tau$ defines a closed positive differential form on $H^1$ and hence a self-adjoint realization. In the Brownian example, $\tau=L$ and $\hat\sigma_S=2\gamma H_0/T$, $H_0=p^2/(2M)$. Equation~(\ref{eq:pure}) then becomes $i\hbar\partial_t\phi=H_0\phi$ exactly. The normalization is important: replacing the coefficient on the left by $\ep$ would double the coherent frequency. The formal time-derivative rate operator introduced above satisfies $\hat\sigma\phi=\hat\sigma_S\phi/2$ on the solution histories. This establishes the spectral factor between the formal time derivative and the quadratic rate in this model. For the free kinetic realization, the absolutely continuous positive energy spectrum admits a covariant elapsed-time measurement. Its conjugate has the opposite ordered sign, as Appendix~\ref{app:clock} explains. None of these facts proves a self-adjoint, unrestricted physical time operator conjugate to fluctuating total reservoir entropy. Free kinetic rates have continuous spectra. Confinement or a compact coordinate can produce discrete spectra. For example, when a calibrated resonator extension includes a coordinate potential and its rate is proportional to the full harmonic Hamiltonian, its quadratic rate spacing is $2\ep\Omega$, and that of the formal time-derivative rate is $\ep\Omega$. A physical bath transition by one resonator quantum instead transfers energy $\hbar\Omega$ (entropy $\hbar\Omega/T_b$ at a bath temperature $T_b$). The latter identification depends on the reservoir coupling and the counting protocol. At equilibrium, even a positive coherent rate background is compatible with zero mean net bath heat. Appendix~\ref{app:clock} gives the spectral construction and its domain restrictions.

\subsection{Different roles of the symmetric and skew tensors}

In coordinates, the coherent rate operator is
\begin{equation}
 \hat\sigma_S=-\ep^2\partial_\mu(g_{\mu\nu}\partial_\nu)
   -i\ep^2(\partial_\mu f_{\mu\nu})\partial_\nu
 \label{eq:operator}
\end{equation}
A constant $f$ disappears from the scalar bulk generator. A spatially varying $f$ need not disappear. Equations~(\ref{eq:ccr}) and (\ref{eq:fluxdef}) give the self-adjoint physical flux
\begin{equation}
 \hat{\mathcal J}_\mu
 =\tfrac12\{g_{\mu\nu},\hat X^\nu\}
   +\frac{\bt\kb}{4}\partial_\nu f_{\nu\mu}
 \label{eq:resflux}
\end{equation}
This residual flux is divergence-free for constant $\bt$. In two dimensions, its spatial measurement reconstructs $f_{12}$ up to a constant on a simply connected domain. It must also obey positivity of the reconstructed tensor. The method is independent of Hamiltonian spectroscopy but follows from the postulated flux identification; conventional Hamiltonians may obey the same identity. The geometric construction of Refs.~\cite{SonninoSpinorial2026,SonninoDistance2026} has a different sensitivity. For uniformly positive smooth $\tau$ the graded first-order operator with lower block $-i\tau^{1/2}\nabla/\sqrt{2}$ has scalar square $-\partial_\mu(\tau_{\mu\nu}\partial_\nu)/2$. Its commutator with real coordinate functions depends on $g$ alone. The resulting coordinate spectral metric reads
\begin{equation}
 \dd s^2=2\,\dd\bA^{\mathsf T}g^{-1}\dd\bA 
 \label{eq:metric}
\end{equation}
The normalization is that of the graded operator, not that of physical length in space. Appendix~\ref{app:geometry} supplies the norm proof and the reciprocal classical minimum-entropy cost associated with this metric. The skew part changes coherent transport without changing this coordinate distance. A full noncommutative phase-space distance needs an algebra and a representation beyond the multiplication algebra. For a specified single quadratic mode, the phase-space spectral distance between $(|0\rangle+e^{i\varphi_1}|m\rangle)/\sqrt2$ and $(|0\rangle+e^{i\varphi_2}|m\rangle)/\sqrt2$ is $\sqrt{2\theta/m}|\sin((\varphi_1-\varphi_2)/2)|$ for $m\ge3$, with normalized commutator scale $\theta=2\ep/\Omega$. The pair $m=4$, $\varphi_1=-\varphi_2=\pi/2$ has identical coordinate and force marginals but a nonzero phase-space distance. The appendix specifies the oscillator extension and its observable algebra. This distance is not fixed solely by Eq.~(\ref{eq:metric}) \cite{CagnacheMoyal,AnandanAharonov,DeffnerCampbell,SivakCrooks}.

\section{Determination of (\texorpdfstring{\(f\)}{f}) by microscopic correlations}
\label{sec:f}

At fixed frequency, the matrix of ordered quantum flux spectra $S(\omega)$ is positive Hermitian. Its imaginary antisymmetric part is compatible with quantum mechanics. The equilibrium Gibbs canonical spectrum is $K(\omega)=[1-e^{-\hbar\omega/(\kb T)}]S(\omega)/[\hbar\omega/(\kb T)]$. Detailed balance implies $K(-\omega)=K(\omega)^{\mathsf T}$. A nonnegative normalized frequency filter $w$ then gives a positive-semidefinite Hermitian candidate tensor
\begin{equation}
 \tau^{[w]}=\frac1{2\kb}\int\frac{\dd\omega}{2\pi}\,w(\omega)K(\omega)
 \label{eq:filter}
\end{equation}
Only the odd part of $w$ contributes to its imaginary skew tensor. An even filter cancels this contribution. This statement concerns canonical correlations at equilibrium, not the real antisymmetric part of the retarded static Hall response. The two sectors of Eq.~(\ref{eq:fourH}) illustrate the distinction. At zero momentum, the opposite circular absorption lines have weights proportional to $a_1=1.5-0.45\sin(x/\ell)$ and $a_2=1.5+0.45\sin(x/\ell)$ after canonical frequency weighting in the low-temperature limit. Equal weighting of the two positive-frequency lines yields $f_{12}^{[w]}/g^{[w]}=0.3\sin(x/\ell)$. In contrast, the scalar Born kernel projected before taking the slow response is reversible and isotropic. Its skew tensor vanishes at this order. The two tensors cannot be equated without a physical coarse-graining prescription. Ordinary scalar momentum-transfer collision noise is real symmetric even though it fixes a positive $\bt$. If the spectral ratio were the local coherent ratio, Eq.~(\ref{eq:resflux}) would give a transverse residual drift of about $124\cos(x/\ell)\,\mu$m/s using the center-patch dc scale. For a rectangular orbit of width $\pi\ell$ and height $\ell$, completing the square in the coherent Hamiltonian gives the relative geometric phase 0.60 rad. Both predictions are conditional on that identification. A slow angular-frequency window and a positive-frequency interband absorption window are not the same experiment. We propagated Eq.~(\ref{eq:fourH}) on a two-dimensional grid without projecting out internal components. A scalar potential flattened the lower-band bottom and a moving harmonic guide transported the prepared state through the rectangle in 40 ms. The two propagation directions gave final-state overlaps of 0.99936 and 0.99669 on two grids, with conventional phases $0.00042$ and $-0.00589$ rad. These phases are not milliradian-converged. The lower-band frozen-symbol weight along one sampled coarse-grid path stayed above 0.999996. Appendix~\ref{app:interferometer} gives the numerical protocol. No reservoir coherent shifts enter this propagation. These results identify a possible discriminator, not a demonstrated residual thermodynamic curvature.

\section{Classical transport and thermodynamic uncertainty relations}
\label{sec:classical}

A pure coherent equation cannot by itself yield irreversible relaxation of a reduced distribution. A reservoir or an appropriate coarse-graining is needed. A coupled quadratic tracer-reservoir model provides an explicit construction \cite{Caldeira,Ford,HuPazZhang,Grabert,Hanggi,Weiss}. For symmetric positive definite mass and friction matrices $M,R$, the sequential classical and short-memory limit gives
\begin{align}
 \dd\bm q &= M^{-1}\bm p\,\dd t,\nonumber\\
 \dd\bm p &= (\bm F-RM^{-1}\bm p)\dd t+
                  \sqrt{2\kb T R}\,\dd\bm W_t
 \label{eq:langevin}
\end{align}
The mean stationary current is $R^{-1}\bm F$. Hence $L=TR^{-1}$ and $D_q=\kb T R^{-1}$, the Onsager and Einstein relations. With fixed classical parameters, the commutator matrix vanishes with $\hbar$, but the diffusion tensor remains finite. Appendix~\ref{app:classic} gives the convergence argument, including the treatment of the memory kernel. This is a controlled model limit and not a derivation of arbitrary macroscopic transport laws from Eq.~(\ref{eq:pure}). The TUR question requires another distinction. Canonical uncertainties compare conjugate observables in a state. A stationary stochastic TUR relates the variance of a time-integrated current to the mean total entropy produced during its measurement \cite{Barato2015,Gingrich2016,Horowitz2020}. One does not replace the other. In the driven Brownian model, the classical long-time ratio
$\Sigma_t\operatorname{Var}Q_t/\mean{Q_t}^2$ reaches $2\kb$ for one channel, despite a nonzero microscopic $\bt$ before the classical limit. For finite observation times in the underdamped model, the relevant classical stationary Markov-jump bound need not apply unchanged. The symmetrized quantum noise spectrum adds a positive correction to a specified Brownian statistic, bounded by $\bt^2(1-e^{-x})/(24x)$ in units of $\kb$, with $x=\gamma t$ in an ideal Ohmic model. At $\bt=10^{-8}$ and $x=1$ the bound is $2.63\times10^{-18}$. In this model a positive CCR scale does not impose a positive excess over the long-time TUR; the algebra alone does not imply a universal excess. A secular bosonic heat-transport model satisfies its local-detailed-balance Markov TUR, whereas quantum coherent conductors can violate the classical ratio outside its hypotheses. Quantum-appropriate bounds have their own conditions \cite{Agarwalla,LiuSegal,Brandner18,Brandner25,Brandner25LD}. Appendix~\ref{app:tur} gives three comparisons. We establish coexistence under stated assumptions; we do not derive a new TUR from the canonical algebra.

\section{A restriction on coherent dynamics and its experimental test}
\label{sec:nulltest}

The central issue is now the physical content of the autonomous coherent law. A generic Schr\"odinger Hamiltonian can have nonquadratic dispersion when projected onto a collective band. Equation~(\ref{eq:pure}) selects a more restricted class, namely local second-order coordinate generators with $\tau=\tau(\bA)$ and constant $\bt$. It implies a sharp algebraic test, even when $g$ and $f$ vary in space. Introduce $H_{\rm M}=\hbar\hat\sigma_S/(2\ep)$ and the canonical translation $U(\bm k)=\exp(i\bm k\cdot\hat{\bA})$. One has $U^\dagger\hat X^\mu U=\hat X^\mu+\ep k^\mu$. A direct expansion gives
\begin{equation}
 U^\dagger H_{\rm M}U
 =H_{\rm M}+\hbar k^\mu\hat{\mathcal J}_\mu+
          \frac{\hbar\ep}{2}k^\mu g_{\mu\nu}k^\nu
 \label{eq:kick}
\end{equation}
Equation~(\ref{eq:kick}) gives more information than the vanishing higher orders. Define $E(k)=\langle U^\dagger(k)HU(k)\rangle$ in a fixed state, taking $\bm k=k\bm u$ along a chosen direction $\bm u$. The odd and even parts satisfy
\begin{align}
 E(k)-E(-k)&=2\hbar k\,u^\mu\langle\hat{\mathcal J}_\mu\rangle,\nonumber\\
 E(k)+E(-k)-2E(0)&=\hbar\ep k^2 u^\mu\langle g_{\mu\nu}\rangle u^\nu
 \label{eq:oddeven}
\end{align}
These are absolute calibration tests when the flux, $g$, and $\ep=\bt\kb/2$ have independent operational definitions. The quadratic response should not be used to fit $g$ and then cited as evidence for the same law. Higher orders are absent. Equivalently,
\begin{align}
 [\hat\alpha_\mu,[H_{\rm M},\hat\alpha_\nu]]&=\hbar\ep g_{\mu\nu}\\
 [\hat\alpha_\rho,[\hat\alpha_\mu,[H_{\rm M},\hat\alpha_\nu]]]&=0
 \label{eq:triple}
\end{align}
The proof uses no approximation in $\bm k$. An added scalar coordinate potential cancels in the translation response. This is an exact consequence of the postulated form, not a generic quantum identity. For the same fixed preparation and direction, the fourth finite difference
\begin{equation}
 \mathcal Q_4(k)=E(2k)+E(-2k)-4E(k)-4E(-k)+6E(0)
 \label{eq:q4}
\end{equation}
vanishes for the mesoscopic generator on its moment domain. The corresponding restriction is meaningful in a specified thermodynamic coordinate representation. If a nonlinear force identification changes the translation itself, the two sides no longer compare the same experiment.

\subsection{A microscopic comparison with a nonquadratic band}

For the homogeneous lower band of Eq.~(\ref{eq:disp}), define $r=vp/\Delta$ for a physical momentum shift $p=\hbar k$. A band-preserving translation yields
\begin{equation}
 \mathcal Q_4^{\rm band}=2(1+\lambda)\Delta
 [4\sqrt{1+r^2}-\sqrt{1+4r^2}-3]
 \label{eq:q4band}
\end{equation}
The quadratic terms cancel. Spinor-preserving kicks in the full four-component Hilbert space, by contrast, have zero fourth difference because the full symbol is quadratic in momentum. This distinction is essential. The proposed test concerns the reduced coherent thermodynamic sector and a translation within it. In the homogeneous band the opposite momentum-space Berry connections cancel in a local product gauge, but a sudden translation need not remain in that band. One must prepare the dressed state and independently verify the band-preserving shift.
\begin{figure}[htbp]
\centering
\includegraphics[width=\linewidth]{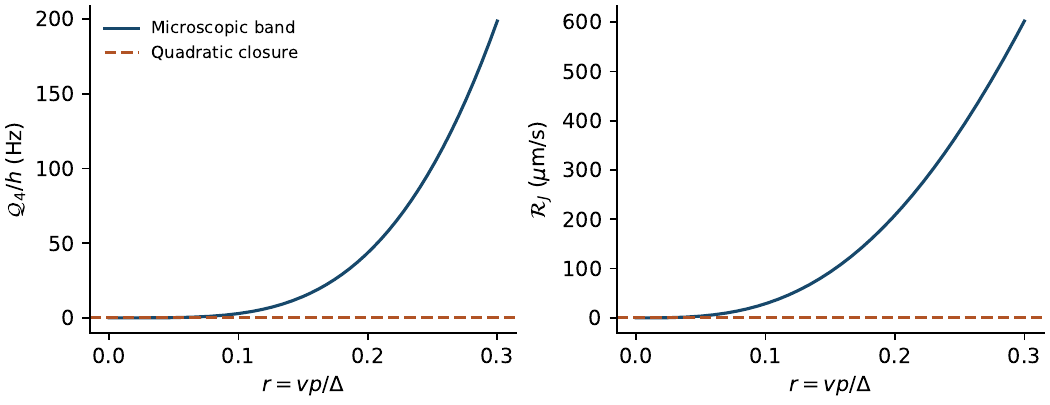}
\caption{Left: conventional fourth finite difference for the lower band at $\lambda=1$, in frequency units. Right: residual velocity $v(2p)-2v(p)+v(0)$ in the same model. The zero line is the mesoscopic quadratic-closure prediction conditional on the independent variable identification.}
\label{fig:null}
\end{figure}
At $r=0.2$, the conventional band gives $\mathcal Q_4/h=43.653$ Hz. The null prediction of the coherent equation is zero. The same comparison for the velocity yields $208.4\,\mu$m/s versus zero (Fig.~\ref{fig:null}). These are model-based predictions, not a new experimental effect. A null result is also compatible with an ordinary quadratic effective Hamiltonian. A nonzero response would reject the exact local closure for that sector if its domain conditions had been established beforehand.

\subsection{Proposed interferometer}

A symmetric momentum-reversal protocol can remove the odd response. In one arm the wave packet evolves for half the interrogation time with momentum shift $p$, then for the other half with $-p$; the reference evolves with no shift. Both arms return to their initial momentum. Perform this operation for shift $p$ and shift $2p$. The unwrapped phase combination $\mathcal P_4=\Phi_{2p}-4\Phi_p$ vanishes for a homogeneous quadratic generator and ideal translations. In a variable-coefficient region the exact result concerns the initial phase derivative (the energy finite difference), not an arbitrary finite-time echo, since the shifted Hamiltonians need not commute. For a narrow packet in the homogeneous microscopic band,
\begin{equation}
 \mathcal P_4^{\rm band}=-\frac{t}{2\hbar}\mathcal Q_4^{\rm band}
\end{equation}
At $t=10$ ms and $r=0.2$, the phase is $-1.371$ rad. Gaussian momentum averaging at a dimensionless standard deviation of 0.05 gives $-1.340$ rad and visibilities 0.9979 and 0.9746 for the two shifts. The conventional dispersion of spin-orbit-coupled atomic bands can be measured by established momentum-resolved spectroscopy \cite{Cheuk2012}. Berry and quantum metric contributions can be studied separately \cite{Berry1984,Panati2002,Ozawa2018}. The proposed pulse sequence for this model still needs laboratory design. Independent phase errors of 0.05 rad would give a combined error of 0.206 rad, under an uncorrelated statistical model. Systematic phase errors, pulse mismatch, phase wrapping, band leakage, and reservoir shifts must be controlled. The refined mean collision rate suggests a no-event fraction near 0.9783 during 10 ms (a constant-rate estimate), but neither a constant rate nor a unitary conditional reservoir evolution is established for the whole protocol. Appendix~\ref{app:null} supplies the finite-width computation and the criteria for interpreting a result. The null prediction is parameter-free, but the odd and even responses also need to be compared with Eq.~(\ref{eq:oddeven}) using independent calibrations. The test is not parameter-free in its domain of applicability. The same coherent sector, the canonical force-shift calibration, and the tolerances of the local closure must be fixed without using the measured phase. Independent measurements of purity and collision activity do not by themselves establish that closure at finite momentum. This is how the test can delimit the regime of the theory rather than make it unfalsifiable.

\section{Conclusions}
\label{sec:conclusions}
We have investigated whether the canonical formulation of mesoscopic irreversible thermodynamics proposed in our earlier work has a microscopic physical basis and experimentally accessible consequences. The results answer the five questions posed in the introduction, within the domains specified for each model.

\noindent First, the calibrated force and displacement of a Brownian tracer provide an exact realization of the canonical algebra. The corresponding free coherent equation is equivalent to microscopic kinetic evolution. Collective fluctuation limits explain how a central coefficient can also emerge for more general calibrated observables. The quadratic tracer--reservoir construction recovers classical irreversible transport through a classical and short-memory limit. This provides a concrete microscopic realization and macroscopic correspondence, with no assumption that every microscopic quantum system admits the same mesoscopic sector.

\noindent Second, the quantization coefficient acquires an operational interpretation in terms of microscopic relaxation and transport. In reciprocal scalar response models it is fixed by the temperature and integrated current correlation time. The finite-transfer collision identity gives a second calibration, incorporating the actual dispersion and the momentum-transfer distribution. The nonlinear-band results resolve a small but nonzero difference between these calibrations, both of order $3.08\times10^{-4}$. The illustrative dilute-gas calculation also gives a scale of order $10^{-8}$ under specified conditions. These results explain why the earlier heuristic coefficient can be small, but do not validate its original numerical assumptions. A common scalar coefficient is not universal; several channels can require a matrix, and the central calibration can depend on the preparation.

\noindent Third, canonical operator uncertainty and stochastic TURs constrain different information. Our Brownian and heat-transport examples show their compatibility when the observables and hypotheses are specified. The classical long-time Brownian ratio can reach the usual TUR bound despite a nonzero microscopic canonical scale. The algebra alone supplies neither a new stochastic TUR nor a universal excess over the existing bound.

\noindent Fourth, the coherent entropy-rate operator has a definite microscopic energy interpretation in the calibrated Brownian model. Its spectrum and the formal time-derivative spectrum differ by a factor of two on coherent histories. Quantization of that rate in a confined model need not imply quantization of physical reservoir entropy exchange. The symmetric transport tensor determines the coordinate spectral metric and, in reciprocal classical transport, the minimum entropy cost. The skew tensor can contribute to the coherent flux without changing that metric. A frequency-symmetric equilibrium filter cancels the imaginary antisymmetric correlation, whereas phase-sensitive interband correlations can retain it. Their identification with the local coherent tensor still requires an independent physical prescription.

\noindent Fifth, the proposed coherent evolution can be tested quantitatively. Its local quadratic form fixes the odd and even responses to canonical force translations and requires the fourth finite difference to vanish. The conventional nonlinear band investigated here gives a contrasting ideal phase of approximately $-1.37$ rad for a 10 ms interrogation. A measurement can reject the exact closure or constrain its accuracy if the sector, observable calibration, and applicable tolerances have been established independently. A null result alone cannot distinguish the mesoscopic equation from an ordinary quadratic effective Hamiltonian.

\noindent The principal contribution is thus the connection between the previously postulated thermodynamic algebra, microscopic transport calibrations and experimentally testable restrictions on the coherent dynamics. A universal scalar quantization coefficient, a general microscopic entropy-production clock, a microscopic constitutive rule for the local skew tensor and an experimentally confirmed distinct coherent signature remain open. The present results identify a concrete domain in which the formalism can be assessed and a quantitative way to investigate its physical applicability.

\clearpage
\appendix
\section{Response calibration, central limits and the sum rule}\label{app:response}

\subsection{Translation-covariant force estimation}

For the Brownian Hamiltonian coordinate $q$ and momentum $p$, the stationary response $\mean p=F/\gamma$ determines the slope $a=\gamma/T$ of the affinity estimator. Consider a normalized POVM $G(B)$ on real affinity outcomes, invariant under $U(b)=e^{-ibp/\hbar}$ and calibrated under $V(c)=e^{icq/\hbar}$:
\[
 U(b)^\dagger G(B)U(b)=G(B),\qquad V(c)^\dagger G(B)V(c)=G(B-ac)
\]
We take the spinless representation of the Weyl relations with a simple momentum spectrum and finite second moments. The first property makes the operator characteristic function $M(u)=\int e^{iux}G(\dd x)$ a function of $p$. The second gives $V(c)^\dagger M(u)V(c)=e^{iuac}M(u)$. The operator $M(u)e^{-iuap}$ commutes with both Weyl groups and hence is scalar. Positivity of the POVM implies positivity of the operator block matrix with entries $M(u_j-u_k)$. Indeed, it is the Gram matrix of the functions $e^{-iu_jx}$ in a Naimark dilation. Conjugating by the diagonal unitaries $e^{iu_jap}$ leaves the scalar matrix of the characteristic function, so that function is positive definite. Bochner's theorem supplies a probability measure $\kappa$. Thus
\[
 G(B)=\int\kappa(\dd\nu)\,\chi_B(ap+\nu\Id).
\]
For a noise distribution of finite variance, choosing its mean to be zero gives the first moment $ap$ and the second moment $(ap)^2+\operatorname{Var}\kappa$. The calibrated commutator is invariant under this classical smearing; noise increases the measured marginal force variance. This argument uses the covariant estimation framework \cite{Helstrom,Holevo,CarmeliPOVM}. An apparatus using bath records, spatial information, or internal states need not meet these premises.

In a displacement--current fluctuation algebra, the quantum central limit has the form
\[
 [F(A),F(B)]=\sum_x\omega([A,\tau_x B])\Id
\]
under suitable translation invariance, summable clustering and regularity. Independent identically prepared copies provide a simple case: $N^{-1/2}$-normalized sums of centered observables have a limiting commutator equal to the one-copy expectation. Indeed, for independent copies define $\bar A_N=N^{-1}\sum_{a=1}^N A_a$ and $F_N(A)=\sqrt{N}(\bar A_N-\omega(A)\Id)$. Operators on distinct copies commute, so
\[
 [\bar A_N,\bar B_N]=\frac1{N^2}\sum_{a=1}^N[A_a,B_a],
 \qquad [F_N(A),F_N(B)]=\frac1N\sum_{a=1}^N[A_a,B_a]
\]
The expectation of the first is $\omega([A, B])/N$, whereas the second tends to $\omega([A,B])\Id$ in the regular independent-copy fluctuation limit. The limiting statement is in the fluctuation representation, with appropriate moment and regularity conditions, not operator-norm convergence of unbounded displacements. In free transport the Gibbs momentum marginal can be used in normalizable states with finite displacement moments; a uniform Gibbs state for an unconfined position on the real line is not a trace-class density operator. More general versions appear in Refs.~\cite{Matsui02,Matsui03,Jaksic09,Verbeure,Bratteli,MichoelModes}. One cannot use this theorem for a volume-normalized polarization without checking its nonlocal position weight and limit. Nor is the resulting symplectic matrix necessarily nondegenerate. For independent spins with mean polarization $r$ along $z$, $[F(\sigma_x),F(\sigma_y)]=2ir\Id$. It vanishes when $r=0$. These examples limit the scope of any microscopic realization of Eq.~(\ref{eq:ccr}).

\subsection{Canonical current correlation}

Let $j_\mu=i[H,\alpha_\mu]/\hbar$ and define the Gibbs canonical product with centered observables by
\[
 (A;B)_T=\int_0^1\Tr(\rho_T^{1-s}\delta A\rho_T^s\delta B)\dd s,
 \quad K_{\mu\nu}(t)=(j_\mu(t);j_\nu)_T
\]
For a regular finite-volume Gibbs system, put $C_{\mu\nu}=\hbar^{-2}\mean{[\alpha_\mu,[H,\alpha_\nu]]}_T$. With weights $w_a=e^{-E_a/(\kb T)}/Z$, the spectral product of $j_\mu,j_\nu$ gives
\[
 K_{\mu\nu}(0)=\frac{\kb T}{\hbar^2}
 \sum_{a,b}(w_a-w_b)(E_b-E_a)
 (\alpha_\mu)_{ab}(\alpha_\nu)_{ba}=\kb T C_{\mu\nu}
\]
For example, the matrix element of $j_\mu$ is $i(E_a-E_b)(\alpha_\mu)_{ab}/\hbar$; the logarithmic-mean weight in the canonical product is $\kb T(w_a-w_b)/(E_b-E_a)$. In the double commutator, the two terms obtained from the outer commutator combine to the same ordered-pair sum after interchanging $ a$ and $ b$ in the second term. All ordered pairs enter this sum, so there is no factor $1/2$. Degeneracies use the continuous logarithmic-mean weight. We take the appropriate dissipative thermodynamic or reservoir limit before evaluating the dc response of an unbounded transport coordinate. A finite confined oscillator or an isolated conductor need not give a nonzero normal dc mobility. Assume that the displacement coordinates commute and that $[\alpha_\mu,j_\nu]$ has central limiting block $i\hbar C_{\mu\nu}$ and the other blocks satisfy the desired canonical conditions. In a time-reversal-invariant state, the commutator of two even observables or two odd observables has zero expectation when these observables are Hermitian. For $L=A/\kb$, reciprocal and positive, the calibration $X=L^{-1}j$ gives $[\alpha_\mu,X^\nu]=i\hbar(CL^{-1})_{\mu\nu}\Id$. This proves Eq.~(\ref{eq:matrix}); $K(0)A^{-1}$ is similar to the symmetric positive $A^{-1/2}K(0)A^{-1/2}$. The matrix transforms by similarity under $\alpha\mapsto S\alpha$, $X\mapsto S^{-\mathsf T}X$. A general antisymmetric or singular response is outside the proposition. Unequal eigenvalues do not determine a unique common scalar time normalization for Eq.~(\ref{eq:pure}). In a scalar dipole-current convention with causal admittance $Y$ for mechanical force, $K(0)=\kb T c$, where $c$ is the high-frequency inertial coefficient, e.g., $1/M$ in Brownian transport. With Fourier convention $e^{i\omega t}$,
\[
 S_{jj}(\omega)-S_{jj}(-\omega)=2\hbar\omega\operatorname{Re}Y(\omega),
 \quad c=\frac2\pi\int_0^\infty\operatorname{Re}Y(\omega)\dd\omega
\]
The former is the commutator (dissipative Kubo) spectrum for the same current and force. The latter follows by causality and the inertial asymptotic $Y\sim ic/\omega$, with the usual sum-rule regularity and no omitted singular weight. $Y$ and $S$ can be measured without assuming the thermodynamic CCR. Drude charge transport provides the same relation with the circuit charge and inverse inductance; for a gas of free carriers an extensive normalization must appear in both $K(0)$ and $A$. Heat and matter diffusion use the projected independent currents and susceptibility metric, not a velocity autocorrelation substituted regardless of units \cite{Ashcroft,Mahan,Kubo1966,Clerk,Schoelkopf}. The formula is a correlation-time calibration, not evidence that all heat currents have an exact canonical partner. Memory friction with finite integral also fits it: for the causal scalar memory kernel $\gamma\Lambda e^{-\Lambda t}$, $Y(s)=[M(s+\gamma\Lambda/(s+\Lambda))]^{-1}$, so $Y(0)=1/(M\gamma)$ and the inertial sum rule is unchanged. For weakly dissipative circuit models, the noise and calibration can be checked using established quantum circuits and optomechanics \cite{Wallraff,Blais,Schuster,Aspelmeyer,Pekola,PekolaKarimi,PekolaCal}. A confined resonator requires a ringdown or free-mobility convention rather than its vanishing dc charge admittance.

\section{Discrete collision fluctuations and finite transfer}\label{app:collision}

\begin{figure}[!htbp]
\centering
\includegraphics[width=.73\linewidth]{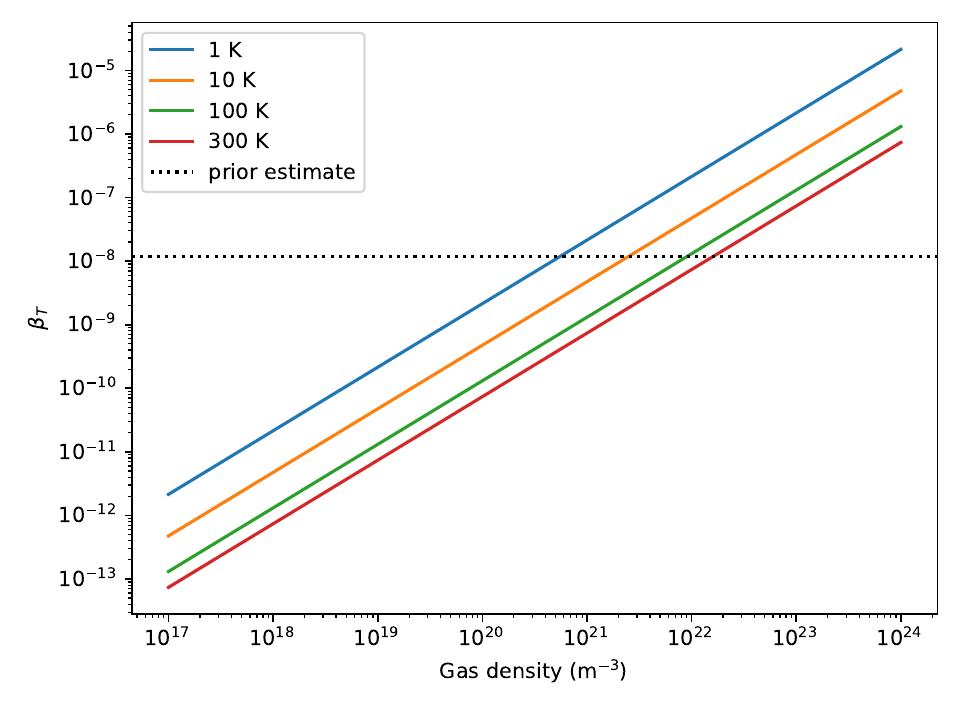}
\caption{Thermodynamic quantization coefficient $\bt$ as a function of gas number density $n$ at $T=1$, $10$, $100$ and $300$ K, calculated for a heavy tracer ($M=131\,\mathrm u$) in a Maxwell gas ($m=4\,\mathrm u$) with quantum hard-sphere scattering radius $a_s=0.3$ nm. The dotted horizontal line marks the earlier heuristic value $1.2\times10^{-8}$. At $300$ K this value is reached near $n=1.6\times10^{22}\,\mathrm{m}^{-3}$. The curves are model estimates within the dilute, nondegenerate, slow-drag approximation, not measured values.}
\label{fig:gas}
\end{figure}

For reversible jumps with generator
\[
 \mathcal C a(p)=\int W(p,Q)[a(p+Q)-a(p)]\dd Q
\]
and $\pi(p)W(p, Q)=\pi(p+Q)W(p+Q,-Q)$, a change of variables yields the symmetric Dirichlet form (nonnegative when its two arguments coincide)
\[
 \mean{a,-\mathcal C b}_\pi
 =\tfrac12\int\pi W[a(p+Q)-a(p)][b(p+Q)-b(p)]\ \! \dd p\dd Q
\]
Taking $a=p_i,b=p_j$ gives Eq.~(\ref{eq:collisionfluct}) since $\mathcal C p_j=A_j$. Taking $a=v_i,b=p_j$ gives $\mean{v_i,-A_j}_\pi$. Gibbs integration by parts on the decaying momentum density shows
\[
 \mean{\partial_{p_i}(-A_j)}_\pi=\frac{\mean{v_i(-A_j)}_\pi}{\kb T}
\]
With $[q_i,F(\hat p)]=i\hbar\partial_{p_i}F(\hat p)$ on a regular domain, this proves Eq.~(\ref{eq:collbeta}). Under independent-copy fluctuation averaging and finite second moments, the mixed commutator becomes central. For strictly convex $E$,
$[\bm v(p+Q)-\bm v(p)]\cdot Q>0$ whenever $Q\ne0$, so the trace is strictly positive if the Gibbs collision measure assigns positive weight to nonzero transfers. In an isotropic band, the matrix is scalar and positive. Positivity of each eigenvalue in an anisotropic process does not follow from the trace, even with equilibrium detailed balance. The force scale also depends on the state used for the central limit; the result fixes a Gibbs calibration, not arbitrary preparation independence. For a heavy tracer of mass $M$ in a dilute Maxwell gas of mass $m$ and reduced mass $\mu=mM/(M+m)$, the transport cross section
\[
 \sigma_{\rm tr}(u)=\int(1-\cos\theta)
 \frac{\dd\sigma(u)}{\dd\Omega}\dd\Omega
\]
weights the momentum transferred by each collision. In the slow-drag, heavy-tracer approximation ($M\gg m$), expanding the Maxwell-shifted velocity distribution gives the friction
\[
 \zeta_{\rm drag}=\frac{n\mu m}{3\kb T}\mean{u^3\sigma_{\rm tr}(u)},
 \quad \gamma=\zeta_{\rm drag}/M ,
 \quad \bt=\frac{2\hbar n\mu m}{3M(\kb T)^2}\mean{u^3\sigma_{\rm tr}(u)}
\]
To obtain the factor $1/3$, average the momentum change along an incoming relative velocity $\bm u$ over the scattering angles to get $-\mu\sigma_{\rm tr}(u)\bm u$. The collision rate contributes another $u$. Expanding the normalized bath density at small tracer velocity $\bm V$ introduces $+m\bm u\cdot\bm V/(\kb T)$ in the relative-velocity density defined as tracer minus bath velocity. Isotropy gives $\langle u u_i u_j\sigma_{\rm tr}\rangle=\delta_{ij}\langle u^3\sigma_{\rm tr}\rangle/3$. The force is $-\zeta_{\rm drag}\bm V$. The angular integral uses momentum transfer rather than total cross section. For quantum hard-sphere scattering of radius $a_s$, wave number $k_u=\mu u/\hbar$, and phase shifts determined by $\tan\delta_l=j_l(k_u a_s)/y_l(k_u a_s)$,
\[
 \sigma_{\rm tr}(u)=\frac{4\pi}{k_u^2}\sum_{l\ge0}(l+1)
 \sin^2(\delta_{l+1}-\delta_l).
\]
With Maxwell speeds, the moment becomes
\[
 \mean{u^3\sigma_{\rm tr}(u)}
 =\frac2{\sqrt\pi}\left(\frac{2\kb T}{m}\right)^{3/2}
 \int_0^\infty z^2e^{-z}\sigma_{\rm tr}(\sqrt{2\kb T z/m})\dd z
\]
The classical constant-cross-section limit has $\mean{u^3}=8\sqrt{2/\pi}(\kb T/m)^{3/2}$. The partial-wave expression retains the phase differences of the scattering amplitudes. We use $m=4\,\mathrm u$, $M=131\,\mathrm u$, $a_s=0.3$ nm and compare Gauss--Laguerre quadrature orders 96 and 160 in the accompanying gas code. The resulting 300 K density for $1.2\times10^{-8}$ is near $1.6\times10^{22}\,\mathrm{m}^{-3}$ and $na_s^3\simeq4.4\times10^{-7}$. Diluteness and nondegeneracy are checked in the output table. These parameters need not represent a biological system. The quantum linear Boltzmann equation permits more general cross sections and finite recoil \cite{Hornberger,Vacchini,LandauQM}. Figure~\ref{fig:gas} shows how the collision calibration varies with gas density and temperature for the selected tracer and scattering radius. At fixed temperature, the coefficient is proportional to the density in the dilute-gas approximation.
\FloatBarrier
\section{Nonlinear dressed band and numerical collision kernel}\label{app:band}

\begin{figure}[!htbp]
\centering
\includegraphics[width=\linewidth]{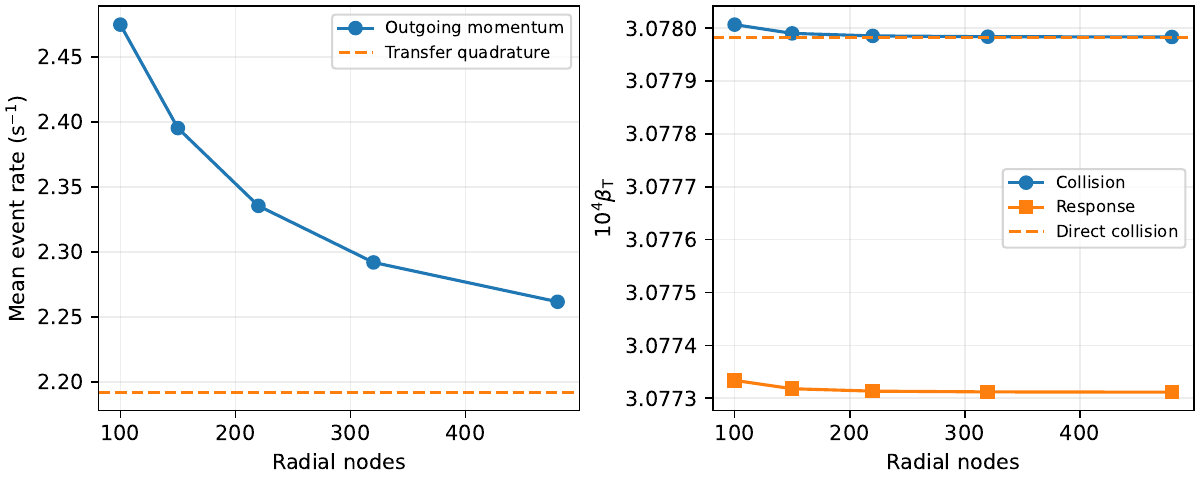}
\caption{Quadrature refinement at the center patch of the nonlinear dressed band. The left panel compares the mean event rate from outgoing-momentum integration with the independent transfer-coordinate result $2.192110\,\mathrm{s}^{-1}$ (dashed line). The right panel shows the corresponding collision-based and dc-response estimates of $\bt$, multiplied by $10^4$, together with the direct transfer-coordinate collision estimate (dashed line). The refined collision and response values differ by approximately $0.0218\%$. This comparison tests numerical convergence within the chosen Born model; it does not bound physical model errors.}
\label{fig:collision_audit}
\end{figure}

For the selected $\lambda>0$, $\zeta<0$, the four frozen eigenvalues have internal contribution $s_1 d+\lambda s_2d+\zeta s_1s_2d^2/\Delta$ with $s_1,s_2=\pm1$ and $d=\sqrt{\Delta^2+v^2p^2}$. The three differences from the $(-,-)$ eigenvalue are $2d(1-\zeta d/\Delta)$, $2d(\lambda-\zeta d/\Delta)$ and $2d(1+\lambda)$, all strictly positive. The two factors of the lowest internal eigenvector are $u_-(p)$ and $u_-^*(p)$. Their momentum-space Berry connections cancel in a local product gauge; both eigenvectors are independent of $x$ for the frozen symbol. Higher-order space-adiabatic terms need not cancel \cite{Panati2002}. For the scalar contact coupling, the projected overlap of incoming and outgoing spinors is the real number
\[
 \mean{u_-(p+Q)|u_-(p)}\mean{u_-^*(p+Q)|u_-^*(p)}
 =\frac{1+\widehat d(p+Q)\cdot\widehat d(p)}2,
 \quad d=(vp_x,vp_y,\Delta)
\]
Here the notation denotes scalar products. Its square is the factor $\mathcal F$ in the Born rate density. Let $m_b$ be the bath mass, $U_0$ the two-dimensional Fourier contact coupling (energy times area), $n_b$ the surface density, and $\delta E=E_-(p+Q)-E_-(p)$. A normalized Maxwell bath momentum density $\varphi_b(p_b)$ yields the structure factor
\begin{align}
 S_b(Q,\delta E)&=\int \dd^2p_b\,\varphi_b(p_b)
 \delta\left(\delta E+\frac{(p_b-Q)^2-p_b^2}{2m_b}\right)\nonumber\\
 &=\frac{m_b}{|Q|\sqrt{2\pi m_b\kb T}}
 \exp\left[-\frac{m_b}{2\kb TQ^2}
                 \left(\delta E+\frac{Q^2}{2m_b}\right)^2\right]
\end{align}
The local kernel is
\[
 W_x=\frac{2\pi n_b}{\hbar}\frac{|U_0|^2}{(2\pi\hbar)^2}
       \mathcal F(p,Q)S_b(Q,\delta E)
\]
The Gaussian formula gives $S_b(Q,\delta E)/S_b(-Q,-\delta E)=e^{-\delta E/(\kb T)}$. The spinor factor is symmetric under reversing the transfer. Hence $\pi(p)W_x(p,Q)=\pi(p+Q)W_x(p+Q,-Q)$, which establishes detailed balance. This is a weak-coupling Born construction, not a measured two-dimensional scattering amplitude. A physical contact interaction in 2D requires a specified finite-range or renormalized coupling. Our use of $U_0=0.1\hbar^2/\mu$, $\mu=Mm_b/(M+m_b)$, approximates a weak short-range interaction over the sampled momenta. The bath degeneracy parameter $n_b2\pi\hbar^2/(m_b\kb T)$ is 0.087. We neglect density correlations, higher scattering orders and bath-induced coherent shifts. For the polar quadrature write $p=(\Delta/v)r$, $a=\Delta/(2Mv^2)$, $a_b=\Delta/(2m_b v^2)$ and $\vartheta=\kb T/\Delta$. The dimensionless compensated energy is $e(r)=(a+\zeta)r^2-(1+\lambda)(\sqrt{1+r^2}-1)$. Both $e''$ and $e'/r$ have lower bound $2a-3>0$. This verifies convexity globally in the selected model. The projected kernel depends only on radial momenta and their relative angle. Its zeroth and first angular Fourier components $K_0, K_1$ define the total event rate $\nu(r)=\int K_0(r,r')r'\dd r'$ and the first-harmonic collision inverse $\mathcal L_1=\nu-K_1$ (where the radial measure is included in the integral operator). The code uses Gauss--Legendre nodes on $[0,1.3]$ and a shifted uniform angular grid to avoid evaluating $Q=0$ exactly. The thermal momentum scale is about 0.142, so the upper cutoff is far in the Gibbs tail. The near-forward diagonal has a nonsmooth angular average; the mean total rate converges more slowly than the drag. With normalized radial weight $r e^{-e/\vartheta}$, the response corrector is the solution $\mathcal L_1 u=e'$. Then $g=v^2\mean{e'u}/(2\kb)$, and
$\mean{\partial_{p_i}v_i}=v^2\mean{e''+e'/r}/(2\Delta)$.
For the collisional coefficient use $b=\mathcal L_1 r$, so
$\bt^{\rm coll}=\hbar\Delta\mean{e'b}/(\kb T)^2$
These formulae give the initial spatial scan (Table~\ref{tab:coll}); the angular factor $1/2$ results from averaging one Cartesian channel. The initial rates at the center (2.3152, 2.2824, 2.2720 s$^{-1}$) had not converged. We therefore repeat the center calculation using Gauss--Legendre angular integration and an independent transfer-coordinate integration. In the latter method, set $\bm s=\bm r+\bm q$, with $c=\cos(\bm r,\bm q)$, so $s^2=r^2+q^2+2rq c$. The apparent forward singularity cancels against $q\dd q$ in the two-dimensional transfer measure. To avoid cancellation errors, evaluate the energy difference as
\[
 \frac{e(s)-e(r)}{q}=(q+2rc)\left[a+\zeta-
 \frac{1+\lambda}{\sqrt{1+s^2}+\sqrt{1+r^2}}\right]
\]
The remaining integrand is regular in $q$ at zero. The same quadrature evaluates the collision coefficient through the detailed-balance Dirichlet form, with weight $\Delta\bm v\cdot\bm Q$. The response coefficient requires a separate solution of the first-harmonic collision inverse. Table~\ref{tab:audit} compares both methods.
\begin{table}[htbp]
\centering
\caption{Center-patch convergence audit. Entries in the last two columns are multiplied by $10^4$. Radial cutoff $1.3$ and transfer cutoff $2.6$ unless marked by an asterisk (cutoffs $1.5$ and $3.0$, respectively). A dash denotes an inverse not calculated by the direct method.}
\label{tab:audit}
\begin{tabular}{lrrrr}
\toprule
Method & Nodes & Rate (s$^{-1}$) & Collision & Response\\
\midrule
Outgoing & $100\times128$ & 2.474728 & 3.078006662 & 3.077333803\\
Outgoing & $220\times256$ & 2.335367 & 3.077985327 & 3.077313469\\
Outgoing & $320\times320$ & 2.291860 & 3.077983822 & 3.077312034\\
Outgoing & $480\times448$ & 2.261612 & 3.077983311 & 3.077311547\\
Outgoing* & $320\times320$ & 2.302142 & 3.077984063 & 3.077312265\\
Transfer & $40\times64$ & 2.192110 & 3.077983095 & --\\
Transfer & $160\times256$ & 2.192110 & 3.077983095 & --\\
Transfer* & $120\times192$ & 2.192110 & 3.077983095 & --\\
\bottomrule
\end{tabular}
\end{table}
The direct event rate and collision coefficient are stationary to the displayed precision under this refinement and cutoff change. The outgoing-momentum collision estimate at the finest resolution differs from the direct estimate by $2.16\times10^{-11}$ in absolute $\bt$ units. The last response refinement changes $\bt^{\rm resp}$ by $4.87\times10^{-11}$; the cutoff change at 320 nodes changes it by $2.31\times10^{-11}$. As empirical numerical error indicators, we use $3\times10^{-11}$ for the collision estimate (the cross-method discrepancy rounded upward) and $10^{-10}$ for the response (roughly twice the last refinement). Their sum, $1.3\times10^{-10}$, is much smaller than the observed difference $6.72\times10^{-8}$. These are diagnostic scales, not certified bounds or estimates of the physical Born-model error. The latter, including the choice of bath and force readout, is not quantified here. The other spatial patches have not undergone this independent refinement. The audit code, complete log, CSV and regenerated figure accompany the source. For a force $F$, the linearized kinetic stationary equation is $(-\mathcal C)\varphi=Fv_i/(\kb T)$ with perturbed density $\pi(1+\varphi)$. This justifies the dc calibration in Eq.~(\ref{eq:respband}). At finite momentum, $v_i/g$ is not exactly proportional to $p_i$. This fact is one reason the fourth-difference comparison requires a separately validated force translation and a stated tolerance for the canonical closure. Figure~\ref{fig:collision_audit} illustrates the different convergence rates of the mean collision-event rate and the two calibrations of $\bt$. The independent transfer-coordinate calculation resolves the near-forward contribution to the mean rate; the much smaller numerical uncertainty in the coefficient estimates leaves their relative difference distinguishable within the chosen model.
\FloatBarrier
\section{Time orientation and the quadratic rate}
\label{app:clock}

For the free Brownian model, $R=\gamma H_0/T=\hat\sigma_S/2$, and $\ep=\hbar\gamma/T$. On coherent histories, $i\ep\partial_t\phi=R\phi$, so the formal operator $+i\ep\partial_t$ obeys $[\hat\sigma,t]=+i\ep\Id$. This is an auxiliary coordinate relation. In the microscopic momentum space on smooth support away from $p=0$, the elapsed-time expression
\[
 \hat t_H=\frac M2(\hat q\hat p^{-1}+\hat p^{-1}\hat q)
\]
gives $[H_0,\hat t_H]=-i\hbar\Id$ and $[\hat t_H,R]=+i\ep\Id$. The reverse-ordered commutator has a negative sign. The factor of two between $R$ and $\sigma_S$ comes from the quadratic kinetic generator and is not a second quantization constant. For the positive absolutely continuous free rate $R$, use its spectral variable $r$ and constant multiplicity space (two momentum directions in the one-dimensional free model). The Fourier isometry
\[
 (W\psi)(u)=\frac1{\sqrt{2\pi\ep}}\int_0^\infty e^{iru/\ep}\psi(r)\dd r
\]
defines the normalized POVM $E(B)=W^\dagger\chi_B(u)W$. Plancherel's identity gives normalization, and evolution $e^{-iaR/\ep}$ shifts the outcome distribution forward by $a$. The first moment on compact smooth support is $i\ep\partial_r$, with $[t_E,R]=i\ep\Id$. The derivative on the half-line is symmetric but not globally self-adjoint. This agrees with the distinction between domain commutators, covariant time measurements and globally conjugate Weyl operators \cite{AharonovBohm,Busch,Galapon,PageWootters,Giovannetti2015,SmithAhmadi}. A discrete normalizable eigenstate cannot admit a translation-covariant real-line time probability distribution, because that distribution would be invariant under all translations. We do not infer a general entropy-production clock. With $q$ periodic of length $L_q$, the constant-$g$ rate eigenvalues are $\ep^2g(2\pi n/L_q)^2$, $n\in\mathbb Z$. The formal time-derivative spectrum on coherent histories contains half these values. On an interval the corresponding Dirichlet rate eigenvalues are $\ep^2g(n\pi/L_q)^2$, $n\ge1$. These boundary realizations are not global self-adjoint canonical coordinate--momentum pairs (the finite-interval multiplication coordinate does not preserve every momentum domain). The domain matters. For a resonator extension including a physical harmonic potential, not the unmodified force-only generator, the energy spacing is $\hbar\Omega$ and, if its calibrated quadratic rate is proportional to the full harmonic Hamiltonian, the rate spacing is $2\ep\Omega$. For a weak linear resonator--bath coupling, individual one-quantum energy exchanges have magnitude $\hbar\Omega$; the associated reservoir entropy increments have magnitude $\hbar\Omega/T_b$ at bath temperature $T_b$. Multiple-quantum channels or a different coupling can give other exchanges. A separate heat measurement is required. At equilibrium, the Brownian quadratic rate has a positive fluctuation background while the mean net bath heat is zero.

\section{Transport geometry and skew reconstruction}
\label{app:geometry}

Let $\tau$ be bounded smooth uniformly positive Hermitian on $\mathbb R^n$. Define the closed differential operator $A_\tau=-i\tau^{1/2}\nabla/\sqrt2$ from the scalar Hilbert space to its vector copy on $H^1$, and the self-adjoint block operator
\[
 \mathcal D=
 \begin{pmatrix}
 0&A_\tau^\dagger\\A_\tau&0
 \end{pmatrix}
\]
on the product domain. Its square has scalar component $A_\tau^\dagger A_\tau=-\partial_\mu(\tau_{\mu\nu}\partial_\nu)/2$; Eq.~(\ref{eq:pure}) reads $i\partial_t\phi=\ep A_\tau^\dagger A_\tau\phi$. For any real bounded smooth $b$ with bounded gradient, the lower commutator block multiplies by $-i\tau^{1/2}\nabla b/\sqrt2$. Its norm squared is
\[
 \|[\mathcal D,b]\|^2=\tfrac12\operatorname*{ess\,sup}
 (\nabla b)^{\mathsf T}g\nabla b
\]
The imaginary skew part vanishes in a real quadratic form. Integrating the norm constraint along curves bounds the distance between evaluation states by the Riemannian distance for $2g^{-1}$. A truncated distance-to-one-point function is Lipschitz with metric gradient norm at most one almost everywhere and attains that bound, using bounded Lipschitz multiplication observables. The square operator and metric share the transport tensor but respond differently to $f$. For a reciprocal classical controlled trajectory $\dot\alpha=g X_{\rm cl}$, the dissipated entropy along a duration $t$ is $\Sigma=\int\dot\alpha^{\mathsf T}g^{-1}\dot\alpha\dd s$. The metric length $d$ between endpoints gives $t\Sigma\ge d^2/2$ by Cauchy--Schwarz; equality requires an admissible constant-speed minimizing path. For a real nonreciprocal $L$, the fixed-current cost tensor is $L^{-\mathsf T}L_s L^{-1}$, $L_s=(L+L^{\mathsf T})/2$, not generally $g^{-1}$. This restriction is separate from known near-equilibrium thermodynamic friction metrics. A phase-space extension, e.g. a Weyl algebra with two translation derivations, has a metric dependent on the additional scales chosen for those derivations. The normalized coherent-state displacement speed limit is an ordinary quantum speed limit when its generator and variance match the microscopic energy. We claim no independent bound for that case.

\subsection{Phase-sensitive distance in a specified oscillator extension}
For a single oscillator extension $R=(gX^2+\kappa\alpha^2)/2$ with $g,\kappa>0$, set $\Omega=\sqrt{g\kappa}$, $Q=\sqrt{2/g}\alpha$, $P=\sqrt{2/\kappa}X$. Then $[Q,P]=i\theta\Id$ with $\theta=2\ep/\Omega$. The Fock annihilation operator $a=(Q+iP)/\sqrt{2\theta}$ defines the Moyal seminorm $\mathcal L_\theta(b)=\sqrt{2/\theta}\|[a,b]\|$ on self-adjoint Schwartz matrix observables. This choice extends the multiplication algebra and is not unique. For $|\psi_j\rangle=(|0\rangle+e^{i\varphi_j}|m\rangle)/\sqrt2$, the expectation difference has magnitude at most $2|\sin[(\varphi_1-\varphi_2)/2]||b_{m0}|$. Since $[a,b]_{m-1,0}=\sqrt m\,b_{m0}$, $\mathcal L_\theta\le1$ implies $|b_{m0}|\le\sqrt{\theta/(2m)}$. The bound is attained for $m\ge3$ by
\[
 b=\sqrt{\theta/2}\left(e^{i\chi}d_0|m\rangle\langle0|
 +e^{i\chi}d_1|m+1\rangle\langle1|+\mathrm{h.c.}\right)
\]
where $d_0=m^{-1/2}$, $d_1=\sqrt{1+1/m}-1$, and the phase $\chi$ aligns with the coherence difference. The nonzero entries of $[a,b]/\sqrt{\theta/2}$ lie on distinct rows and columns; their magnitudes are $1$, $|\sqrt{m+1}d_1-d_0|$, $1$, $\sqrt{m+2}d_1$ and $\sqrt2d_1$, each at most one. This proves the distance quoted in the text. The coordinate and force marginals of the $m=4$, $\pm\pi/2$ states agree because oscillator wavefunctions are real in the coordinate basis and their Fourier phases are $(-i)^m$. The distance is $\sqrt{\theta/2}$, not a universal minimum distance. A fixed phase-space metric need not be invariant under a nonlinear Hamiltonian. For comparison, pure-state Fubini--Study speed under Eq.~(\ref{eq:pure}) is $\Delta\sigma_S/(2\ep)$, the usual quantum speed bound with the energy generator $\hbar\sigma_S/(2\ep)$. No independent quantum speed inequality follows merely from changing units. From Eq.~(\ref{eq:resflux}) let $R_\mu$ denote the residual flux. In dimension two,
\[
 R_x=-\tfrac\ep2\partial_y f_{12},\quad R_y=\tfrac\ep2\partial_x f_{12},\quad
 \dd f_{12}=\frac2\ep(R_y\dd x-R_x\dd y)
\]
The integrability condition $\partial_xR_x+\partial_yR_y=0$ follows from the skew symmetry. A reconstructed $f$ still has to satisfy $|f_{12}|^2\le g_{11}g_{22}-g_{12}^2$ for positive semidefiniteness, with strict inequality for a positive definite tensor. In higher dimensions, divergence-free changes to $f$ leave $R$ unchanged, so the inverse problem is not unique. Completing the square for constant isotropic $g$ and $\alpha=q$ gives an ordinary gauge Hamiltonian
\[
 H_{\rm M}=\frac{(p-A)^2}{2m_*}-\frac{A^2}{2m_*},\quad
 m_*=\frac{\hbar}{\ep g},\quad A_\mu=-m_* R_\mu
\]
The compensating scalar term is required; one cannot infer a new curvature merely from the presence of a vector potential. Rotating and magnetic models can produce such circulation by conventional means \cite{LiFordMag,LiFordOsc,ChunMagTUR,FilligerReimann}.

\section{Equilibrium skew spectra and the role of projection}
\label{app:skew}

For Hermitian currents, the equilibrium ordered spectrum has positive semidefinite matrix weights $2\pi w_a (j_\mu)_{ab}(j_\nu)_{ba}\delta(\omega-(E_b-E_a)/\hbar)$. Detailed balance gives $S(-\omega)=e^{-\hbar\omega/(\kb T)}S(\omega)^{\mathsf T}$. Multiplication by the positive canonical factor produces $K(-\omega)=K(\omega)^{\mathsf T}$. The even and odd parts of $w$ in Eq.~(\ref{eq:filter}) select the real and imaginary parts, respectively. Positive semidefiniteness follows by integrating positive weights; positive definiteness requires that no nonzero vector is orthogonal to all the selected current-transition amplitudes. The normalization $\int w\dd\omega/(2\pi)=1$ fixes the units and makes $\tau^{[w]}$ a frequency average of the canonical spectral matrix divided by $2\kb$. For a reciprocal scalar channel, $K(\omega)/(2\kb)$ is the dissipative response in the affinity convention; the finite-frequency matrix is not automatically a local constitutive coefficient. A symmetric real low-pass filter, when a regular dc limit exists, selects a real symmetric tensor. An imaginary finite-frequency response is not a real static Hall coefficient. Finite-time open-system coarse-graining also distinguishes the positive damping matrix from its associated Hamiltonian energy shift \cite{Schaller2008,Davies,GKS,Lindblad,Alicki,Spohn80,Spohn}. For Eq.~(\ref{eq:fourH}), at $p=0$ the two single-spin excitation gaps are $2\Delta a_1$ and $2\Delta a_2$ with $a_1=1-\zeta$, $a_2=\lambda-\zeta$. The transition amplitudes $\langle e|j_\mu|0\rangle$ from the ground product state are proportional to $va_1(1,-i)$ and $va_2(1,+i)$. In the positive-frequency spectral weight, the first factor is their complex conjugate, so the first transition contributes negative imaginary $xy$ weight and the second positive weight. The corresponding canonical positive-frequency weights are proportional to $a_j$ at low temperature because $va_j$ is squared and divided by the transition frequency. Thus equal spectral weight over the two lines gives $f/g=(a_2-a_1)/(a_1+a_2)$. The gap frequencies run from 10.5 to 19.5 kHz with the selected parameters. Interband absorption is not slow transport within a prepared pure band. Projecting the physical velocities before coarse-graining removes these matrix elements, just as integrating the canonical spectrum with an even weight cancels the skew part. Another view uses the ordered noise tensor of a Lindblad generator:
\[
 \mathcal L^\dagger(p_i p_j)-(\mathcal L^\dagger p_i)p_j
 -p_i(\mathcal L^\dagger p_j)=\sum_a[L_a^\dagger,p_i][p_j,L_a]
\]
For scalar momentum-transfer jumps $[p_i, L_Q]=Q_iL_Q$, this tensor is real and symmetric. Phase-sensitive internal transition channels can give complex noise matrices, but an independent constitutive rule is needed to identify their imaginary part with Eq.~(\ref{eq:operator}). Positivity of a noise matrix is not that identification.

\section{Recovery of classical irreversible transport}
\label{app:classic}

For finite quadratic oscillator reservoirs including the usual counterterm, the exact full Wigner equation is linear classical Liouville evolution: no Moyal derivative beyond first order survives. Choose physical Gaussian initial ensembles whose Wigner covariances converge as $\hbar\to0$. Thermal oscillator factors obey $\hbar\coth(\hbar\omega/(2\kb T))\to2\kb T/\omega$. Linear propagation followed by marginalization proves finite-time Gaussian convergence for the reduced tracer. The Gaussian qualification matters; this argument is not a general classical limit for arbitrary quantum preparations. After the classical limit, a reservoir continuum giving $R\Lambda e^{-\Lambda t}$ for the causal friction kernel yields a generalized Langevin equation with Gaussian force covariance $\kb T R\Lambda e^{-\Lambda|t-s|}$. We choose initial bath coordinates in shifted equilibrium at the tracer position to avoid initial slip. The integrated noise over duration $u$ has covariance $2\kb T R[u-(1-e^{-\Lambda u})/\Lambda]$. Its finite-dimensional distributions converge to those of a Brownian noise with rate $2\kb T R$. The fourth moments of its increments are bounded by a constant times $u^2$, providing tightness on compact intervals. Integrating the friction convolution leaves a remainder bounded by $\|RM^{-1}\|\sup_{s\le t}|p(s)|/\Lambda$. The linear integral equation and Gronwall's bound control the momentum there in probability. Continuous dependence yields Eq.~(\ref{eq:langevin}) as $\Lambda\to\infty$. This sequential limit does not require the two limits to commute. The Kramers density then solves
\[
 \partial_t P=-\nabla_q\cdot(M^{-1}pP)-\nabla_p\cdot[(F-RM^{-1}p)P]
       +\kb T\nabla_p\cdot R\nabla_pP
\]
The irreversible momentum flux is $j_p=-RM^{-1}pP-\kb T R\nabla_pP$. With decaying boundaries, entropy production is $T^{-1}\int j_p^{\mathsf T}R^{-1}j_p/P\,\dd q\dd p\ge0$ in this classical model. In the scalar Brownian case the relaxation-dependent CCR goes to zero at fixed $M, R, T$ as $\hbar\to0$; simultaneous large-system limits require separate fluctuation scaling. For a fixed Gaussian bath independently prepared from the system, the exact finite-bath reduced map is a completely positive Gaussian channel: a symplectic block matrix taking initial system and bath variables to the final system has blocks $F, B$ and noise covariance $N=BV_b B^{\mathsf T}$. This channel statement assumes a factorized assignment; it is separate from the correlated shifted-equilibrium preparation used to eliminate classical initial slip. Symplecticity gives $N+i\hbar(J_s-FJ_sF^{\mathsf T})/2=B(V_b+i\hbar J_b/2)B^{\mathsf T}\succeq0$. The matrix inequality is the Gaussian-channel complete-positivity condition. Divisibility in time does not follow. Non-Markovian quantum dynamics requires attention to such distinctions \cite{Rivas,Breuer16,Chruscinski,deVega}. In a scalar high-temperature Markov model, diffusion $D_{pp}=M\gamma\kb T$, $D_{qq}=0$ gives the leading Caldeira--Leggett approximation, not a completely positive semigroup. At fixed drift and zero cross diffusion the inequality $D_{pp}D_{qq}\ge(\hbar\gamma/4)^2$ permits the minimal completion $D_{qq}=\hbar^2\gamma/(16M\kb T)$ \cite{Dekker,Diosi,Sandulescu,Risken}. This extra term vanishes in the classical limit, but positivity alone does not determine the microscopic reservoir. Einstein's diffusion, Langevin's random motion and Kramers' equation provide the macroscopic checks \cite{Einstein,Langevin,Kramers}.

\section{Thermodynamic uncertainty comparisons}
\label{app:tur}

Classical Markov steady-state TURs and their finite-time, first-passage, information and driven variants have distinct hypotheses \cite{Pietzonka17,Horowitz17,DechantSasa,HasegawaVU,Pietzonka16,Polettini,Nardini,Falasco,Li2019,GingrichInference,Garrahan,GingrichPass,BaratoClock,Koyuk,Proesmans,PietzonkaEngine,Fischer}. Here we only compare defined observables and model-specific bounds. We keep the fluctuation theorems \cite{Jarzynski,Crooks} separate from operator uncertainty. For Eq.~(\ref{eq:langevin}), a projected integrated displacement along $u$ has long-time mean rate $u^{\mathsf T}R^{-1}F$ and variance rate $2\kb T u^{\mathsf T}R^{-1}u$. Mean steady total entropy rate is $F^{\mathsf T}R^{-1}F/T$. Thus the long-time entropy-weighted ratio is
\[
 2\kb\frac{(u^{\mathsf T}R^{-1}u)(F^{\mathsf T}R^{-1}F)}
 {(u^{\mathsf T}R^{-1}F)^2}\ge 2\kb
\]
by Cauchy--Schwarz. This is not a finite-time universal underdamped result. For the ideal Ohmic scalar quantum model, use $S^s_{vv}(\omega)=\hbar\omega\coth(\hbar\omega/(2\kb T))\operatorname{Re}[1/(M(\gamma-i\omega))]$. With symmetrized integrated variance and mean stationary dissipated work $F\mean v t/T$, define $\mathcal U_t$. Write $x=\gamma t$ and $z=\bt s/4$. Direct frequency integration yields
\[
 \frac{\mathcal U_t}{\kb}=\frac4{\pi x}\int_0^\infty
 \frac{1-\cos(xs)}{s^2(1+s^2)}z\coth z\dd s .
\]
The integrated noise is finite even though the ideal Ohmic equal-time variance can diverge. The classical result is $2[1-(1-e^{-x})/x]$. Using the partial-fraction expansion $z\coth z-1=2z^2\sum_{n\ge1}(z^2+\pi^2n^2)^{-1}$ gives $0\le z\coth z-1\le z^2/3$. With $\int_0^\infty(1-\cos xs)/(1+s^2)\dd s=\pi(1-e^{-x})/2$, this yields
$0\le(\mathcal U_t-\mathcal U_{\rm cl})/\kb\le\bt^2(1-e^{-x})/(24x)$.
This establishes the bound quoted in the text without numerical integration. Finite bandwidth changes the noise; the statistic is not a universal quantum trajectory TUR. For a weakly coupled secular bosonic mode of frequency $\Omega$ connected to reservoirs $T_h>T_c$, write $u_b=\gamma_b n_b$, $d_b=\gamma_b(n_b+1)$, $n_b=[e^{\hbar\Omega/(\kb T_b)}-1]^{-1}$. Count net absorption from the hot bath and put $a=u_hd_c$, $b=u_cd_h$, $r=\gamma_h+\gamma_c$. For the backward tilted birth--death generator, use the eigenfunction $z^n$ at occupation $n$. Define $u=u_h+u_c$, $d=d_h+d_c$, $u_\chi=u_he^\chi+u_c$ and $d_\chi=d_he^{-\chi}+d_c$. Dividing the tilted generator acting on $z^n$ by $z^n$ gives $u_\chi z-u+n(u_\chi z+d_\chi/z-u-d)$. The coefficient of $n$ vanishes for the root of $u_\chi z^2-(u+d)z+d_\chi=0$ that tends to $1$ as $\chi\to0$. Since $d-u=r>0$, this yields the stationary cumulant-generating eigenvalue near $\chi=0$
\[
 \lambda(\chi)=\frac{r-\sqrt{r^2-4[a(e^\chi-1)+b(e^{-\chi}-1)]}}2
\]
Differentiation gives $j=(a-b)/r$ and variance rate $v=(a+b)/r+2(a-b)^2/r^3$. With local detailed balance $a/b=e^{\mathcal A}$, $\mathcal A=\hbar\Omega(T_c^{-1}-T_h^{-1})/\kb$, the dimensionless ratio $\mathcal A v/j=\mathcal A\coth(\mathcal A/2)+2\mathcal A(a-b)/r^2\ge2$. The counted energy is the actual reservoir exchange, in contrast to the quadratic rate spectrum. Counting conventions and exchange statistics follow standard treatments \cite{Levitov,Bagrets,Timpanaro,HasegawaFT}. In a coherent contact model with three states $0,L,R$, Hamiltonian $H/\hbar=g_c(|L\rangle\langle R|+|R\rangle\langle L|)$, local injection rates $f_L=[1+e^{-\mathcal A/2}]^{-1}$, $f_R=1-f_L$, and extraction $1-f_b$, tilting left-port jumps yields a coherent noise different from the classical symmetric intersite rate model with identical dc occupations and current. At $\mathcal A=4$, $g_c=0.3311$, the local-contact ratio is about 1.60, versus 2.58 for its classical comparison. The included code calculates them directly from the finite Liouvillian. This is an example of a local coherent model, not an unrestricted thermal Davies description or a test of the scattering bound of Ref.~\cite{Brandner25}. The literature discusses coherence-enhanced constancy and linear-response or ballistic bounds \cite{Ptaszynski,Macieszczak}. A population--current fluctuation pair in the resonant contact has zero mean commutator (the stationary intersite coherence is purely imaginary), despite a finite current. Thus coherence alone does not force the mesoscopic algebra.

\section{Four-component propagation}
\label{app:interferometer}

The archived calculation uses dimensionless $x/\ell,y/\ell$, momentum $vp/\Delta$ and time $\Delta t/\hbar$, with $\eta=\hbar v/(\Delta\ell)=0.0159155$. It uses centered first and standard second finite differences and a rectangular Dirichlet grid, $x/\ell\in(-2,\pi+2)$, $y/\ell\in(-2,3)$. For the Weyl symbol involving $\zeta p_x^2$, the discretized operator uses $\{\zeta,p_x^2\}/2+\eta^2\zeta''/4$ in dimensionless units. The cross term uses $\{\zeta,p_x\}p_y/2$. The static Hamiltonian includes the scalar compensation $\Delta(1+\lambda-\zeta)$ that flattens the local minimum. The harmonic guide $V_g/\Delta=0.75|\bm x/\ell-\bm x_c/\ell|^2$ moves in a rectangle with corners $(0,0),(\pi,0),(\pi,1),(0,1)$. Each equal-duration leg follows the quintic interpolation $10s^3-15s^4+6s^5$. Initial states are the lowest eigenvector of the full guided finite-grid Hamiltonian. We use scalar-potential half steps and a sparse exponential of the static four-component Hamiltonian for the central step. Reverse the path to compute the other arm. The normalized overlap phase is $\arg\mean{\Psi_{\rm CW}|\Psi_{\rm CCW}}$ in inner-product notation.
\begin{table}[htbp]
\centering
\caption{Full propagation output. Time steps are in units $\hbar/\Delta$. The overlap phase is not converged to a milliradian; the projected phase uses a different readout (return-state postselection).}
\begin{tabular}{rrrrr}
\toprule
Grid & Step & Visibility & Overlap phase (rad) & Projected phase (rad)\\
\midrule
$64\times48$ & 0.79939 & 0.999361 & $+0.000416$ & $7.650\times10^{-5}$\\
$84\times60$ & 0.39969 & 0.996688 & $-0.005889$ & $5.901\times10^{-5}$\\
\bottomrule
\end{tabular}
\end{table}
The two grids change spatial and temporal spacing together, so no separate error bound follows. A discarded 12 ms trial gave poor path tracking and overlap about 0.034; 40 ms was chosen to improve recombination. Norm error in the recorded runs was below $10^{-12}$. The return probabilities were 0.9972 and 0.9869. The band-weight check used a Fourier frozen-symbol projector with the centered-difference momentum and sampled twenty points in one trajectory. It is not a proof of exact adiabatic invariance. The complete system evolves unitarily; the motional state alone need not remain pure after tracing out internal variables. A nonzero bath rate would introduce a conditional non-Hermitian term $-i\hbar\sum L_Q^\dagger L_Q/2$ and a coherent reservoir shift; neither term enters the archived phases. Thus the small conventional phase should not be used as a certified residual bound for a real experiment.

\section{Force-translation null test and finite-width averaging}
\label{app:null}

On a common core invariant under translations $U(k)$, $U^\dagger X^\mu U=X^\mu+\ep k^\mu$, while $U$ commutes with $g,f$. Expanding both factors in $H_{\rm M}$ leaves a linear term $\hbar k^\mu(\tau_{\mu\nu}X^\nu+X^\nu\tau_{\mu\nu}^*)/2$ and a quadratic term $\hbar\ep k^\mu g_{\mu\nu}k^\nu/2$. This proves Eqs.~(\ref{eq:kick}) and (\ref{eq:triple}) and implies the exact fourth difference of Eq.~(\ref{eq:q4}) for any fixed vector state of finite energy. The identity survives coordinate-only potentials and coordinate dependence of $g,f$. It does not survive in general if $\tau$ depends on $X$ or the generator is nonlocal in time. Nor can it determine the appropriate force definition independently of the transport calibration. For the conventional homogeneous band, the translation $U_P(k)$ acts as a shift of the scalar momentum wave function in the product-spinor gauge, i.e. maps the lower eigenvector at $p$ to the lower eigenvector at $p+\hbar k$. It is a different physical operation from an instantaneous bare momentum shift on all four spin components. A slowly applied force with band tomography is a candidate realization of this projected translation. Controls introduce dynamical phases and possible leakage, which must be characterized separately. Our exact expression Eq.~(\ref{eq:q4band}) follows by adding the five energies of Eq.~(\ref{eq:disp}). Its sign is positive for nonzero $r$ as follows by concavity of $\sqrt{1+z}$: $\sqrt{1+4z}-1<4(\sqrt{1+z}-1)$. The direct flux difference is
\[
 \mathcal R_J=v(2p)-2v(p)+v(0)
 =2(1+\lambda)vr\left[\frac1{\sqrt{1+r^2}}-\frac1{\sqrt{1+4r^2}}\right]
\]
In the canonical mesoscopic model, use $J_{\rm phys}=\mathcal J$, for which the shifted expectation changes linearly by $\ep g k$. This is different from the formal unsymmetrized constitutive flux. The quadratic inverse mass inferred from the response calibration is $\ep g/\hbar$; at the center it corresponds to $7.692\,\mathrm u$, compared with $7.747\,\mathrm u$ at the bare band minimum. The former contains a thermal average of the curvature. Their approximately $0.72\%$ inverse-mass difference is not a direct discrepancy between identically prepared states. In a homogeneous band, shifted Hamiltonians commute. The echo amplitude for a momentum distribution $P_s$ is
\[
 \mathcal A_p(t)=\int\dd^2P\,P_s(P)\exp\left\{-\frac{it}{\hbar}
 \left[\frac{E(P+p)+E(P-p)}2-E(P)\right]\right\}
\]
We integrate a Gaussian with component standard deviation $s\Delta/v$ using Gauss--Hermite product quadrature. We remove the center-momentum phase before computing the complex average and restore it for unwrapping. This agrees with continuous phase unwrapping if the residual complex amplitude does not cross the principal-argument branch cut along the interrogation-time path. For the reported widths and shifts, a check on 201 sampled times between 0 and 10 ms found no branch crossing or small visibility. The largest absolute residual argument was about 0.66 rad. This sampling is a numerical diagnostic, not a proof of absence of a branch crossing for arbitrary widths or longer times. We calculate $\mathcal P_4=\arg\mathcal A_{2p}-4\arg\mathcal A_p$. At $r=0.2$ and 10 ms the zero-width result is $-1.3714$ rad. The following finite-width results agree between quadrature orders 48 and 96 to the displayed accuracy:
\begin{center}
\begin{tabular}{rrrr}
\toprule
Width $s$ & Residual phase (rad) & Visibility $p$ & Visibility $2p$\\
\midrule
0.03 & $-1.36133$ & 0.99971 & 0.99648\\
0.05 & $-1.34013$ & 0.99786 & 0.97460\\
0.10 & $-1.12730$ & 0.97094 & 0.76518\\
\bottomrule
\end{tabular}
\end{center}
Equation~(\ref{eq:oddeven}) also specifies the absolute odd and even slopes from separately calibrated flux, transport tensor and commutator scale. Measuring the fourth difference alone tests for departures from quadratic behavior at the selected shifts. The energy combination is measurable by initial phase slopes even for inhomogeneous $g$; a finite-time echo in that setting has additional commutators from its ordered pulses. The echo values above do not include pulse duration and bath phase. The code implements only this homogeneous ideal experiment. A vanishing fourth difference at the sampled momenta does not establish a globally quadratic generator. For spectroscopy, five independent energy errors $h\delta\nu$ give $\delta\mathcal Q_4/h=\sqrt{70}\delta\nu$. With independent phase errors $\delta\Phi$ one obtains $\delta\mathcal P_4=\sqrt{17}\delta\Phi$. These are statistical propagation formulae, not measured error estimates. At the chosen $r$ the individual ideal phases are about $-65$ and $-261$ rad, so momentum-ratio errors are significant. A fractional mismatch $\delta$ in the doubled momentum produces a spurious residual of about $520\delta$ rad from the quadratic background. Control at the $10^{-4}$ level would limit that contribution to about 0.052 rad. Timing, phase wrapping, trap and pulse phases, coherence and population must be monitored. The wave packets must also recombine in the same internal state. We propose establishing sector and translation criteria from independent measurements before looking at the residual phase. A positive measured null-test signal can reject the exact closure in that calibrated domain; observing zero in a conventional quadratic system cannot establish a distinct mesoscopic law. The nonquadratic conventional band is itself a counterexample to any universal second-order restriction on all quantum effective generators.

\end{document}